# Large-Scale Screening of Perovskite Compositional Space through Generative Adversarial Networks and Machine Learning Property Prediction

Masih Bagheri, Peyman Sahebsara[*]

*Department of Physics, Isfahan University of Technology, Isfahan, 84156-83111, Iran*

ABSTRACT

The vast chemical space of perovskite materials remains a major challenge for systematic exploration, despite recent advances in computational materials discovery. Here, we introduce a generative machine-learning framework that expands the accessible perovskite database by generating 490,000 hypothetical compositions. Our approach employs a tailored generative adversarial network for compositional generation, combined with high-accuracy machine-learning models trained on first-principles data to predict key properties, including formation energy, Goldschmidt tolerance factor, band gap, and metallicity. Comparative benchmarking demonstrates improved predictive performance across the evaluated properties, while interpretability analysis provides insights into the descriptors governing model predictions. A threshold-based screening strategy is subsequently applied to identify candidate compositions by combining thermodynamic, geometric, electronic, and inter-model consistency criteria. This workflow identifies approximately 96,000 compositions satisfying the imposed screening criteria. These results demonstrate the potential of integrating generative models with machine-learning-based property prediction to systematically explore large perovskite compositional spaces for subsequent computational investigation.

## 1. Introduction

The development of functional materials is a cornerstone of technological and industrial innovation, while the discovery of materials with targeted properties has long remained a fundamental challenge in materials science. However, conventional trial-and-error approaches to identifying new materials with desired functionalities are often time-consuming, labor-intensive, and economically prohibitive, particularly in light of the increasing scale and complexity of modern materials research and manufacturing [1, 2, 3, 4].

Perovskites, with the general formula $ABX_3$ have attracted considerable attention in both scientific research and industrial applications owing to their facile synthesis, extensive compositional tunability, and exceptional optoelectronic properties [5, 6]. As a highly versatile class of materials, perovskites exhibit outstanding electronic, optical, ionic, and catalytic properties, making them promising for a wide range of applications, including photovoltaics, light-emitting devices, sensing, and electrochemical technologies [7, 8, 9, 10]. Perovskite materials exhibit a broad range of physical properties that strongly depend on their chemical composition and structural characteristics [11, 12]. Recent first-principles studies have reported diverse electronic, optical, thermodynamic, and thermoelectric properties in halide and oxide perovskites, including variations in band gaps, optical absorption, and thermoelectric performance [13, 14].

In recent years, the integration of machine learning into materials science has accelerated substantially, driven by continuous advances in algorithms, the rapid growth of high-performance computing resources [15], and the increasing availability of large-scale, high-quality materials databases [16, 17]. These developments have contributed to the emergence of the so-called fourth paradigm of scientific discovery [18], in which unprecedented computational capabilities and data-driven approaches enable the identification of hidden patterns and underlying mechanisms in complex materials systems [19]. Consequently, the design, discovery, and optimization of novel materials can be significantly accelerated beyond the capabilities of conventional theory- and experiment-driven approaches [20, 21, 22, 23, 24].

Despite the remarkable success of machine learning in predicting the properties of perovskite materials, most existing studies remain inherently predictive in nature, relying primarily on previously reported compositions [25]. Consequently, the vast combinatorial space of perovskite compositions remains largely unexplored. Moreover, generative approaches rarely incorporate large-scale, property-driven screening of the generated candidates [26]. Addressing this limitation would significantly enhance the practical utility of data-driven methods for discovering novel perovskite compositions beyond those currently available in existing databases.

Generative adversarial networks (GANs) are a powerful deep learning framework designed to model complex, high-dimensional data distributions through adversarial training [27]. This training paradigm enables GANs to capture intricate statistical relationships and latent structures within datasets, making them particularly well suited for scientific applications in which the acquisition of computational or experimental data is technically challenging [28].

[*]Corresponding author
sahebsara@iut.ac.ir (P. Sahebsara)
ORCID(s): 0000-0001-6104-9076 (P. Sahebsara)

In recent years, numerous studies have demonstrated the effectiveness of GANs for the inverse design of materials across diverse material classes, highlighting their potential for exploring vast chemical and structural spaces [29]. For example, Xu et al. introduced a GAN-based efficient sampling strategy for metallic glasses, facilitating the discovery of novel compositions with desirable properties [30]. Dan et al. further extended this approach by applying GANs to sample chemical space for the inverse design of inorganic materials, with an emphasis on generating chemically diverse candidates [31]. Similarly, Agrawal et al. combined GANs with random forest models to generate novel halide perovskites with targeted photovoltaic performance [32].

In this study, we develop a compositional generative screening framework for the large-scale exploration of the perovskite chemical space. A generative adversarial network (GAN)-based architecture is employed to generate approximately 490,000 perovskite compositions. The generated candidates are first evaluated using machine learning models trained on first-principles data to predict their formation energies. Subsequently, a tolerance factor prediction model is applied to identify compositions that fall within the established stability range of the perovskite structure. Their electronic character is then assessed using a classification model that distinguishes metallic from nonmetallic compositions. For the nonmetallic candidates, band gaps are predicted using machine-learning models, and only those compositions for which independent predictors yield closely consistent values are retained. Through this multistage screening strategy, approximately 96,000 compositions satisfy the thermodynamic, structural, and electronic stability criteria. Furthermore, SHAP-based analysis of feature–target relationships provides interpretable insights into the compositional factors governing stability and electronic behavior.

A key contribution of this work is the design of a GAN architecture in which elemental species are ordered by their periodic-table positions and processed through transposed convolutional layers, enabling the model to capture site-resolved periodic trends and generate chemically valid perovskite compositions that extend beyond the training distribution. A further methodological advance is the formulation of a multifidelity band gap predictor that encodes the DFT exchange-correlation functional (PBE or HSE06) as a learnable feature. Coupling this generative framework with multiproperty prediction and inter-model consistency filtering yields a screening pipeline that has not been applied to perovskite discovery at the scale demonstrated. Overall, the proposed framework demonstrates that large-scale compositional generation, coupled with multicriteria evaluation, can systematically expand the accessible perovskite design space while maintaining high predictive reliability.

# 2. Method

## 2.1. Data Collection and Preprocessing

To construct a chemically diverse training space for both generative modeling and property prediction, we assembled a comprehensive collection of perovskite-related datasets derived from established high-throughput computational studies. The curated dataset comprises: (i) a halide perovskite database containing inorganic $ABX_3$ and $A_2BB'X_6$ systems [33]; (ii) a large-scale multinary oxide perovskite dataset [34]; (iii) a hybrid organic–inorganic perovskite dataset [35]; and (iv) an oxide perovskite dataset [36].

For training the GAN model, only compositional information — including A/B/X stoichiometry, site occupancy, and elemental identities — was required. Because the GAN operates exclusively on compositional representations, variations in computational protocols among the source datasets do not affect the consistency of the training process. In contrast, the supervised learning models required target properties, including formation energy, band gap, and tolerance factor. Accordingly, only datasets containing the corresponding target properties were used for training each predictive model. This selective integration ensured that each model was trained on property-specific, internally consistent subsets while still benefiting from the broad chemical diversity of the combined dataset. Although compiled independently, the contributing datasets were generated using closely aligned first-principles workflows. Specifically, all datasets employed plane-wave density functional theory calculations within the VASP–PAW framework using the PBE exchange-correlation functional, with structural and electronic properties evaluated following full geometric relaxation.

All datasets were preprocessed using a standardized protocol to ensure numerical reliability prior to training the predictive models. Features with more than 30% missing values were removed to minimize the impact of sparse data [37]. For the remaining features, missing values were imputed using feature-wise mean imputation [38]. A comprehensive set of descriptors was then generated to represent each perovskite composition as a numerical feature vector suitable for supervised learning. Descriptor generation was primarily based on the default feature sets provided by Matminer [39], Mendeleev and Pymatgen [40], supplemented with statistical descriptors derived from elemental properties. Feature construction was performed at two complementary levels. First, global descriptors were calculated directly from the overall chemical composition. Second, site-specific descriptors were generated by separately characterizing the elements occupying the A, B, and X sites, enabling the models to distinguish the distinct chemical roles associated with each lattice position [41, 42]. Finally, feature redundancy was reduced through correlation-based pruning, in which descriptors exhibiting pairwise Pearson correlation coefficients greater than 0.8 were removed [43, 44].

## 2.2. Generative Adversarial Network Modelling

Preliminary experiments using a conventional GAN yielded generated samples that failed to adequately reproduce valid perovskite compositional patterns, suggesting that the model struggled to learn the underlying sparse, high-dimensional compositional distribution. To explore the compositional space of perovskites, we employed a generative model based on the Wasserstein generative adversarial network with gradient penalty (WGAN-GP) [45, 46]. Compared with conventional GANs, the WGAN-GP framework provides a more stable optimization objective for learning high-dimensional compositional representations, effectively mitigating training instabilities such as oscillatory convergence and mode collapse that commonly arise when modeling sparse chemical data [47]. Formally, the discriminator (critic) is trained by minimizing the following loss function:

$$
\begin{aligned}
L = {} & \mathbb{E}_{\tilde{x} \sim P_g}[D(\tilde{x})] - \mathbb{E}_{x \sim P_r}[D(x)] \\
& + \lambda \mathbb{E}_{\hat{x} \sim P_{\hat{x}}}[(\|\nabla_{\hat{x}} D(\hat{x})\|_2 - 1)^2]
\end{aligned}
\tag{1}
$$

where $D(x)$ denotes the critic network output for an input sample x. The WGAN-GP formulation approximates the Wasserstein distance between the real data distribution $P_r$ and the generator distribution $P_g$. The standard WGAN objective is therefore defined as the difference in expectations between generated samples $\tilde{x} \sim P_g$ and real samples $x \sim P_r$, given by $\mathbb{E}_{\tilde{x} \sim P_g}[D(\tilde{x})] - \mathbb{E}_{x \sim P_r}[D(x)]$.

To enforce the Lipschitz constraint required by the Wasserstein formulation, we adopt the gradient penalty regularization introduced in WGAN-GP [48]. The resulting regularization term is defined as $\lambda \mathbb{E}_{\hat{x} \sim P_{\hat{x}}}[(\|\nabla_{\hat{x}} D(\hat{x})\|_2 - 1)^2]$, where $\lambda$ is a hyperparameter controlling the strength of the penalty, and $P_{\hat{x}}$ denotes the distribution of interpolated samples $\hat{x} = \epsilon x + (1 - \epsilon)\tilde{x}$, where $\epsilon$ is uniformly sampled from the interval [0, 1], $x \sim P_r$, and $\tilde{x} \sim P_g$. This interpolation strategy ensures that the gradient penalty is applied along straight lines between real and generated samples. As a result, it stabilizes training and improves convergence behavior [49]. To ensure that the generator learns the underlying chemical distribution, we monitored the uniqueness of generated compositions throughout training. A persistent nonzero uniqueness rate at convergence, broader elemental coverage than the training set, and controlled extrapolation in latent-space embeddings were used as complementary diagnostics against overfitting.

In our representation, each perovskite is encoded as a two-dimensional tensor that specifies both the site occupancy of each element and its associated chemical descriptors. These descriptors comprise physically meaningful atomic properties obtained from Pymatgen, including atomic radii, electronegativities, thermochemical quantities, and other intrinsic periodic properties. Although this auxiliary information influences the generator during training, the proposed framework is not a fully conditional generative model. Instead, these descriptors provide a chemically informed latent context that guides the generator toward physically plausible element–site combinations without imposing explicit conditioning constraints.

The generator network receives the real material tensor concatenated with a latent vector and produces a new material tensor through a sequence of fully connected (dense) layers followed by one-dimensional transposed convolutional layers. By representing the elements in the dataset as an ordered one-dimensional domain according to their positions in the periodic table, the network can exploit local periodic trends and chemical regularities that would be more difficult to capture using a purely fully connected architecture. Furthermore, the convolutional layers enhance the model’s ability to learn meaningful patterns of elemental occupancy across the 84 possible elements. The final output of the generator is an $(84 \times 4)$ tensor, where the four channels represent (i) an occupancy coefficient and (ii–iv) the assignment probabilities for occupation of the A, B, and X crystallographic sites, respectively. The critic evaluates the generated occupancy tensor by comparing it directly with the occupancy patterns observed in the training data. By learning the spatial and numerical relationships within these tensors, it assesses whether a generated structure exhibits characteristics consistent with realistic perovskite compositions. The critic is implemented as a sequence of fully connected layers, as this architecture provided effective learning while avoiding unnecessary model complexity.

During training, the critic is updated multiple times for each generator update, following the standard WGAN-GP procedure. The gradient penalty term enforces the Lipschitz continuity required for a valid approximation of the Wasserstein distance [48]. The Adam optimizer, with $\beta_1 = 0$ and $\beta_2 = 0.9$, and a gradient penalty coefficient of $\lambda = 10$, as recommended by Gulrajani et al., was used to optimize both the generator and the critic [46]. Prior to training, the input representation was scaled using a Min-Max Scaler, and the model was trained with a batch size of 128. Convergence was considered to have been achieved when the generator consistently fooled the critic while producing novel, chemically consistent A/B/X occupancy configurations. Throughout the training and generation processes, non-perovskite occupancy patterns were progressively suppressed, thereby preserving the structural and compositional consistency of the generated samples. During generation, batches of 128 samples were produced and subjected to the predefined validity and uniqueness checks. Generation was terminated when the fraction of newly generated unique compositions fell below 0.5%, reaching approximately 0.4% at the final generation step.

Following generation, the candidate compositions were evaluated for chemical-formula consistency and A/B/X-site assignment before proceeding to the subsequent prediction stages. The stoichiometric coefficients generated for the constituent elements were first evaluated using a threshold of 0.2; coefficients that could be consistently rounded to integer stoichiometries were retained, whereas compositions that did not yield a valid stoichiometric representation were discarded. The generated site-assignment probabilities were then interpreted probabilistically, and an A/B/X-site assignment was accepted only when the corresponding site probability exceeded 80%. Compositions that could not be associated with any of the previously observed perovskite compositional families were excluded. Chemical validity was further evaluated using charge-neutrality and oxidation-state constraints; compositions for which a chemically consistent charge-balanced oxidation-state assignment could not be established were discarded. These criteria were applied to ensure compositional and chemical consistency of the generated structures.

Direct quantitative comparison with previous generative models is challenging because of differences in training datasets, material classes, and evaluation metrics. Nevertheless, important qualitative differences exist. The WGAN model of Agrawal et al. (2025) is limited to halide perovskites and relies on a compact composition–phase representation, requiring prior phase information. The VAE-based LCMGM framework of Chenebuah et al. (2024) generates oxide perovskite crystal structures but is restricted to a single material family. In contrast, the proposed WGAN-GP is trained on a unified dataset of halide, oxide, and hybrid perovskites. It represents elemental identities according to their positions in the periodic table and employs transposed convolutional layers to learn site-specific occupancy patterns and periodic chemical trends without requiring structural or phase information. This enables chemically informed generation across multiple perovskite families, extending beyond the scope of previous approaches.

### 2.3. Machine Learning Models for Properties Prediction

Machine learning (ML) has emerged as a key enabler of modern materials discovery by providing data-driven frameworks capable of uncovering complex composition–property relationships that extend beyond the practical limits of conventional computational and experimental approaches [50, 51]. By enabling the rapid exploration of vast chemical spaces, ML algorithms play a pivotal role in accelerating the discovery and design of novel functional materials [52]. A growing body of research has demonstrated the effectiveness of ML models in predicting the properties of diverse classes of perovskite materials [53, 54]. In particular, ML methods have been shown to accurately predict thermodynamic stability and formation energies across large datasets of oxide perovskites [55, 56]. These approaches have also been successfully applied to the prediction of band gap energies, where models trained on compositional and structural descriptors have achieved high predictive accuracy for both halide and oxide perovskites [57].

Moreover, gradient-boosted decision-tree (GBDT) frameworks have been successfully applied to large-scale perovskite screening, enabling robust classification of screened compositions and accurate prediction of their properties [58]. To predict the key properties of the generated perovskite compositions, we employed a suite of GBDT models. Compared with linear and kernel-based learning algorithms, these ensemble methods have become a standard tool in computational materials science because they effectively capture the heterogeneous, nonlinear, and multiscale relationships inherent in descriptor spaces derived from chemical compositions [59, 24]. The selected models were chosen for their strong balance between predictive accuracy and generalization performance. Specifically, XGBoost [60], LightGBM [61], and CatBoost are three state-of-the-art implementations of gradient boosting that differ in their tree-growth strategies, optimization schemes, and treatment of categorical features [62].

## 3. Results

### 3.1. Generative Performance of the WGAN-GP Model

The WGAN-GP generator was trained to learn the compositional distribution of perovskite materials. The resulting distributions demonstrate that the model captures the multimodal nature of the underlying chemical space. Detailed network architectures and training hyperparameters are provided in Tables 5 and 6 of Appendix A. The generated compositions were evaluated using quantitative metrics, including composition-level uniqueness and novelty, coefficient-weighted elemental diversity, pairwise compositional distance, and bidirectional nearest-neighbor distance between the generated and training compositional spaces. The definitions and mathematical formulations of these metrics are provided in Appendix B.

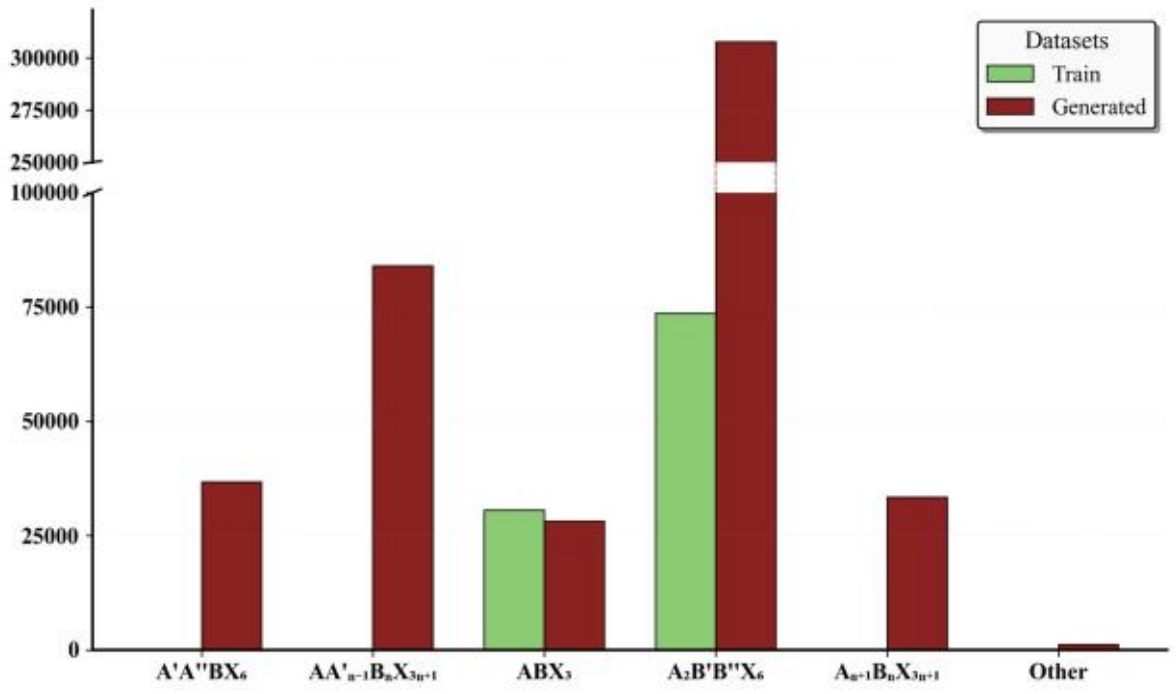

**Figure 1:** Comparison of perovskite structure distributions in training and generated datasets.

Among the generated samples, 36.92% could be assigned, based on their chemical formulas, to one of the predefined perovskite families represented in the reference databases. This criterion evaluates whether the generated elemental combinations and stoichiometric formulas are consistent with the compositional patterns of known perovskite families. Among these generated compositions, 82.74% were compositionally unique after canonicalization of the overall elemental stoichiometry, while 80.43% had canonical compositions that were absent from the training dataset. The uniqueness metric indicates that the generator does not predominantly reproduce duplicate compositions within the generated set, whereas the novelty metric indicates that a substantial fraction of the distinct generated compositions are not exact compositional repetitions of those in the training dataset.

Elemental diversity was further quantified using coefficient-weighted Shannon entropy for each crystallographic site. The corresponding entropy values for the training and generated datasets were 4.866 and 4.753 bits for the A-site, 5.505 and 5.348 bits for the B-site, and 1.014 and 0.953 bits for the X-site, respectively. The slightly lower entropy values of the generated compositions indicate a modest concentration of elemental occupancy toward particular elements relative to the training distribution, while substantial elemental diversity is retained at all three sites. This behavior is consistent with the generator reproducing the dominant site-specific compositional patterns of the training data rather than generating an entirely unconstrained or uniformly distributed elemental space. The geometric diversity of the two compositional spaces was then examined using pairwise Euclidean distances in a site-aware compositional representation. The mean pairwise distance was 1.664 for the generated set, compared with 1.726 for the training set, while the corresponding median distances were 1.5986 and 1.7321, respectively. These values indicate that the generated compositions form a somewhat more compact distribution in the selected compositional representation than the training data. This suggests that the generator preserves the central regions of the learned compositional space while producing fewer compositions that are highly separated from one another. Finally, bidirectional nearest-neighbor distances were used to examine the spatial relationship between the generated and training datasets from both directions. The mean generated-to-training distance was 0.674, compared with 0.723 for the training-to-generated distance, while the corresponding median distances were 0.707 and 0.648, respectively. The relatively small nearest-neighbor distances in both directions indicate substantial spatial proximity between the two compositional spaces. The differences between the mean and median distances suggest that the distributions are not perfectly symmetric. In particular, the higher mean generated-to-training distance relative to its median suggests that a subset of generated compositions lies farther from the training space. Conversely, the lower mean training-to-generated distance suggests that generated compositions provide relatively broad coverage of the central region of the training compositional space.

**Table 1**
Performance comparison of different machine-learning models for predicting the formation energy.

| Model | $R^2_{train}$ | $R^2_{test}(\pm\sigma)$ | $RMSE_{test}$ (eV/atom) |
| --- | --- | --- | --- |
| LightGBM | 0.9523 | 0.9368 ± 0.0041 | 0.1562 |
| CatBoost | 0.9427 | 0.9332 ± 0.0041 | 0.1607 |
| XGBoost | 0.9428 | 0.9319 ± 0.0038 | 0.1621 |

**Table 2**
Performance comparison of different machine-learning models for predicting the Goldschmidt tolerance factor.

| Model | $R^2_{train}$ | $R^2_{test}(\pm\sigma)$ | $RMSE_{test}$ |
| --- | --- | --- | --- |
| XGBoost | 0.9589 | 0.9322 ± 0.0025 | 0.0190 |
| LightGBM | 0.9943 | 0.9627 ± 0.0017 | 0.0141 |
| CatBoost | 0.9986 | 0.9646 ± 0.0015 | 0.0138 |

As illustrated in Figure 1, the generated compositions closely reproduce the relative frequencies of the major perovskite families while simultaneously increasing the density of compositions in high-dimensional regions that are underrepresented in the training dataset. This behavior reflects the primary objective of distribution matching while exploiting the generative model’s ability to explore additional chemically plausible compositions. The substantial number of double-perovskite candidates, for example, indicates that the generator consistently favors chemically stable structural motifs without collapsing onto the dominant modes of the training distribution. To further assess the fidelity of the learned latent space, both the generated and training compositions were projected onto a two-dimensional t-SNE embedding (Figure 2) [63]. The pronounced overlap between the two datasets demonstrates that the WGAN-GP successfully reproduces the chemical manifold defined by known perovskite compositions. Importantly, the generated samples occupy a slightly broader region of the embedding, suggesting controlled extrapolation rather than random drift. This behavior indicates that the generator did not overfit the training distribution and was able to synthesize novel compositions that remain chemically consistent with the underlying data. The corresponding density profiles further support this observation. Although the overall shapes of the distributions are highly similar, the distribution of the generated samples exhibits a smoother tail and a broader variance, consistent with increased compositional diversity.

Direct quantitative comparison with previous generative models is challenging because of differences in training datasets, material classes, and evaluation metrics. Nevertheless, important qualitative differences exist. The WGAN model of Agrawal et al. is limited to halide perovskites and relies on a compact composition–phase representation, requiring prior phase information. The VAE-based LCMGM framework of Chenebuah et al. generates oxide perovskite crystal structures but is restricted to a single material family. In contrast, the proposed WGAN-GP is trained on a unified dataset of halide, oxide, and hybrid perovskites. It represents elemental identities according to their positions in the periodic table and employs transposed convolutional layers to learn site-specific occupancy patterns and periodic chemical trends without requiring structural or phase information. This enables chemically informed generation across multiple perovskite families, extending beyond the scope of previous approaches.

The evolution of the uniqueness metric during training provides additional insight into the stability of the generative process. As shown in Figure 3, the fraction of unique compositions decreases gradually as training progresses, reaching a plateau after approximately 10,000 training steps. This behavior is expected for WGAN-GP models: during the early stages of training, the generator explores the compositional space broadly, whereas in later stages it progressively refines its representation of the underlying data distribution. The gradual reduction in uniqueness, without an abrupt collapse in diversity, indicates a healthy balance between exploration and mode stabilization. Notably, even in the later stages of training, the model continues to generate a nonzero fraction of previously unseen compositions, demonstrating its ability to explore chemically plausible variants while maintaining consistency with the learned distribution.

A more detailed analysis of elemental occupancy across the crystallographic sites further demonstrates the generator’s ability to learn chemically meaningful patterns. As shown in the A-, B-, and X-site occupancy maps (Figure 4), the WGAN-GP model closely reproduces the hierarchical organization observed in the training data, with alkali and alkaline-earth metals predominantly occupying the A sites, transition metals preferentially occupying the B sites, and halides and oxides concentrated at the X sites. This agreement indicates that the generator has successfully learned the implicit chemical principles governing perovskite formation, including preferred oxidation states, ionic-size compatibility, and site-specific elemental preferences. At the same time, the occupancy maps of the generated perovskites exhibit broader elemental coverage than those of the training dataset, with several low-frequency or previously unseen elements appearing with nonnegligible probabilities. These results suggest that the model not only preserves the underlying chemical rules encoded in the training data but also extrapolates beyond them to propose chemically plausible element–site combinations that were not explicitly observed during training.

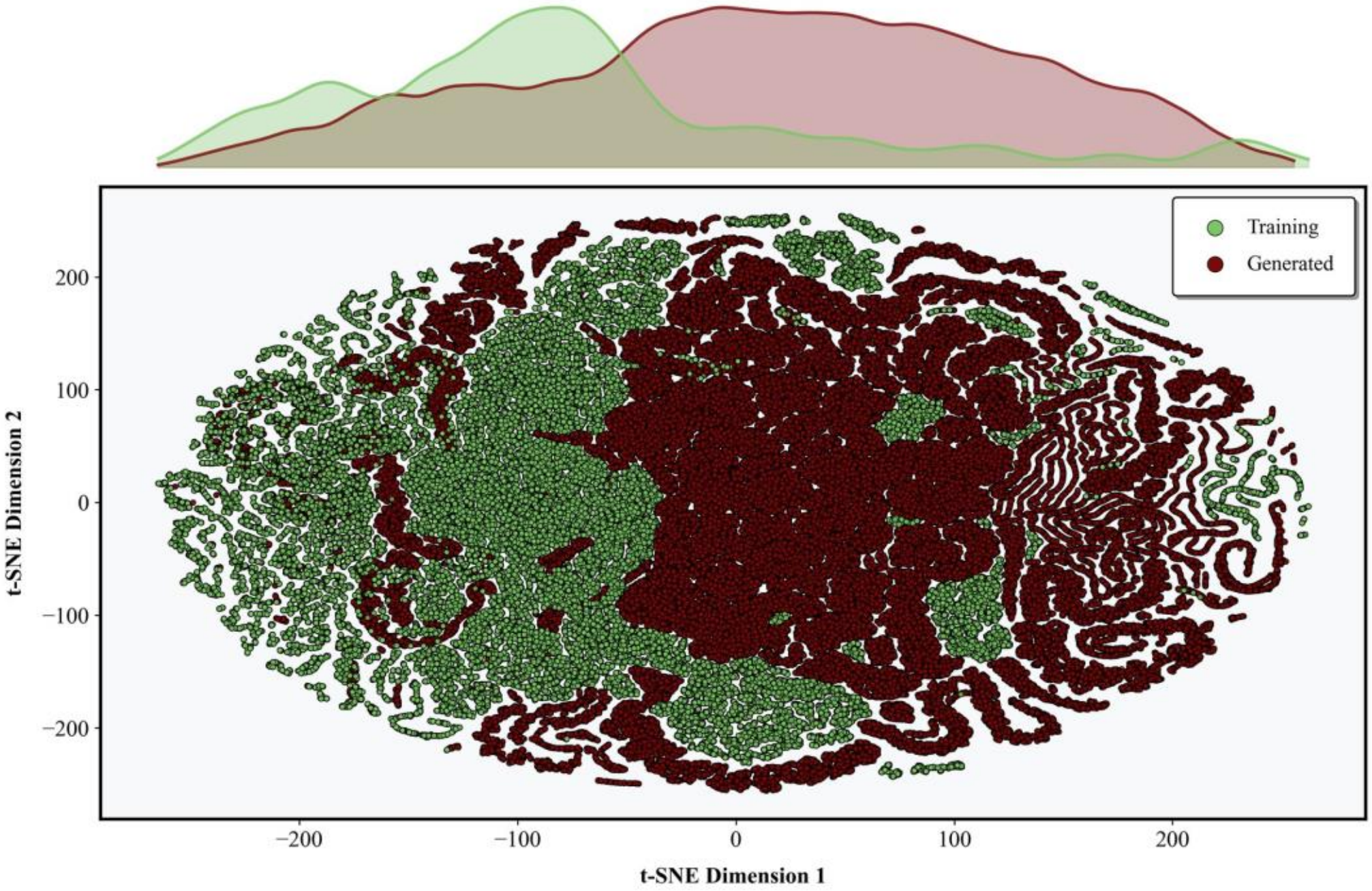

**Figure 2:** t-SNE overlap between training and generated samples.

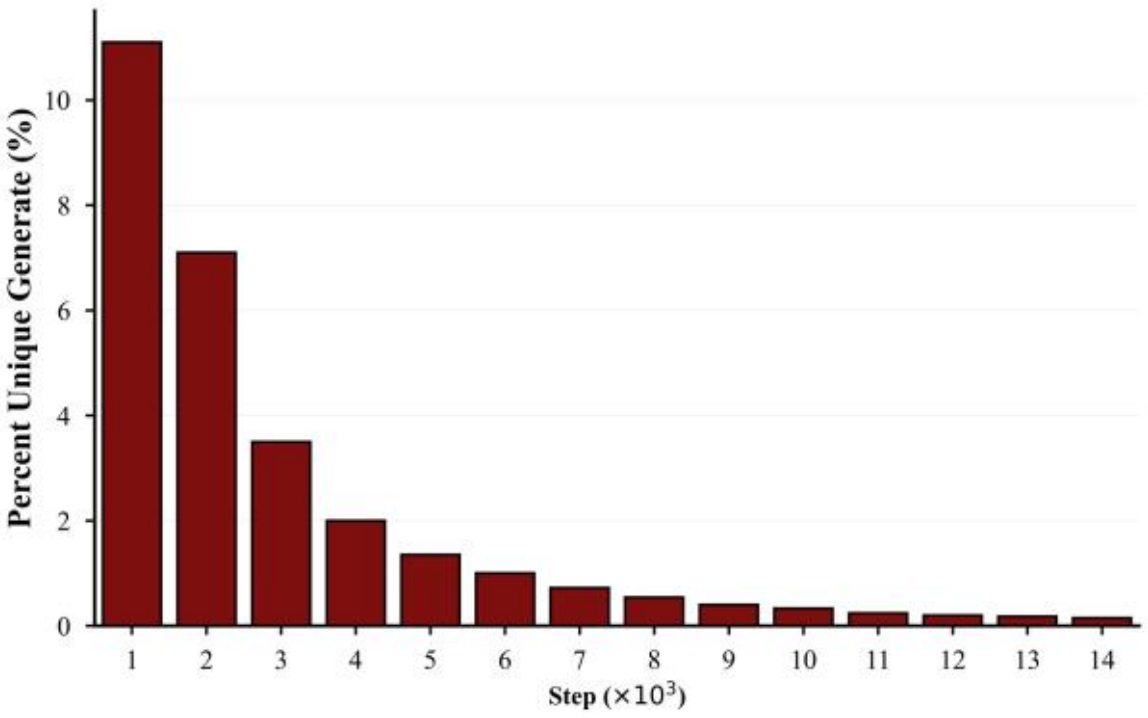

**Figure 3:** Unique generation rate during training.

Several complementary analyses confirm that the WGAN-GP has learned the chemical principles governing perovskite formation. Although the fraction of unique generated compositions steadily declines during training, it remains nonzero even at the final stage (Figure 3), suggesting that the generator continues to explore new regions of the compositional space instead of simply reproducing known examples. Elemental occupancy maps reveal site–element combinations absent from the training data (Figure 4), and t-SNE projections show that the generated distribution extends beyond the training distribution (Figure 2), consistent with controlled extrapolation rather than replication.

## 3.2. Models Performance of Properties Prediction

The order of property prediction and analysis in this section follows the sequential screening strategy adopted in this study rather than reflecting a hierarchy of material properties. Formation energy and the Goldschmidt tolerance factor are first used as initial screening criteria, followed by predictions of metallic or nonmetallic character and band gap for the remaining candidates. For model development, the dataset of each task was divided into training and held-out test subsets using an 80:20 split with a fixed random seed of 42. To prevent data leakage, missing values were imputed and descriptors were standardized using statistics computed from the training subset only, and these transformations were then applied to the test subset. Model robustness was then systematically evaluated using 10-fold cross-validation [64], ensuring that the reported performance reflects both predictive accuracy and generalization across different data partitions [65]. Model hyperparameters were optimized using Bayesian optimization implemented with the Optuna framework [66],enabling efficient exploration of the high-dimensional hyperparameter space. The final hyperparameter settings for each model are provided in appendix A. Feature selection was performed using a wrapper-based approach [67]. The remaining features were ranked according to their intrinsic model importance, and the optimal number of top-ranked features was determined using Optuna to maximize predictive performance while minimizing model complexity [68].

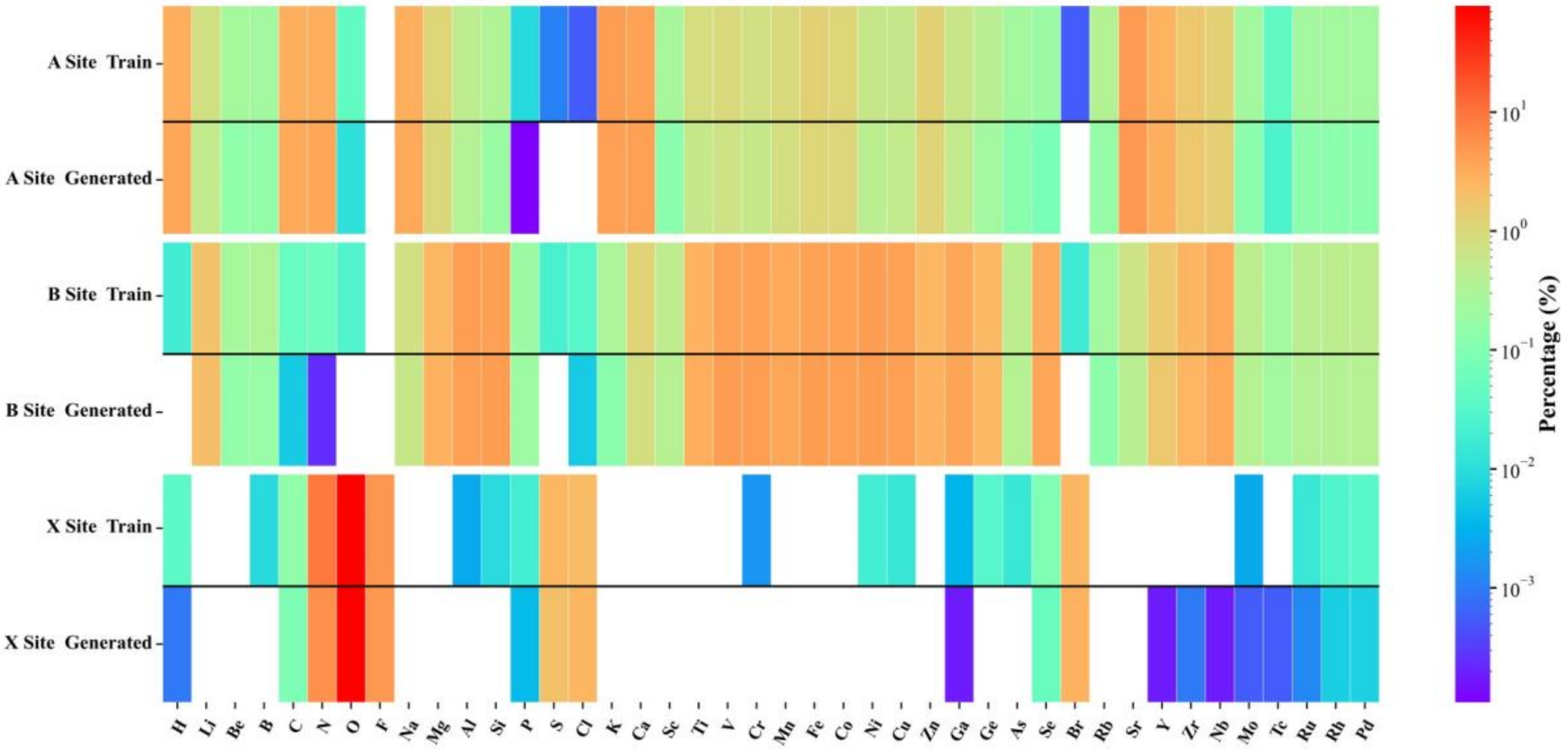

(a) (list)

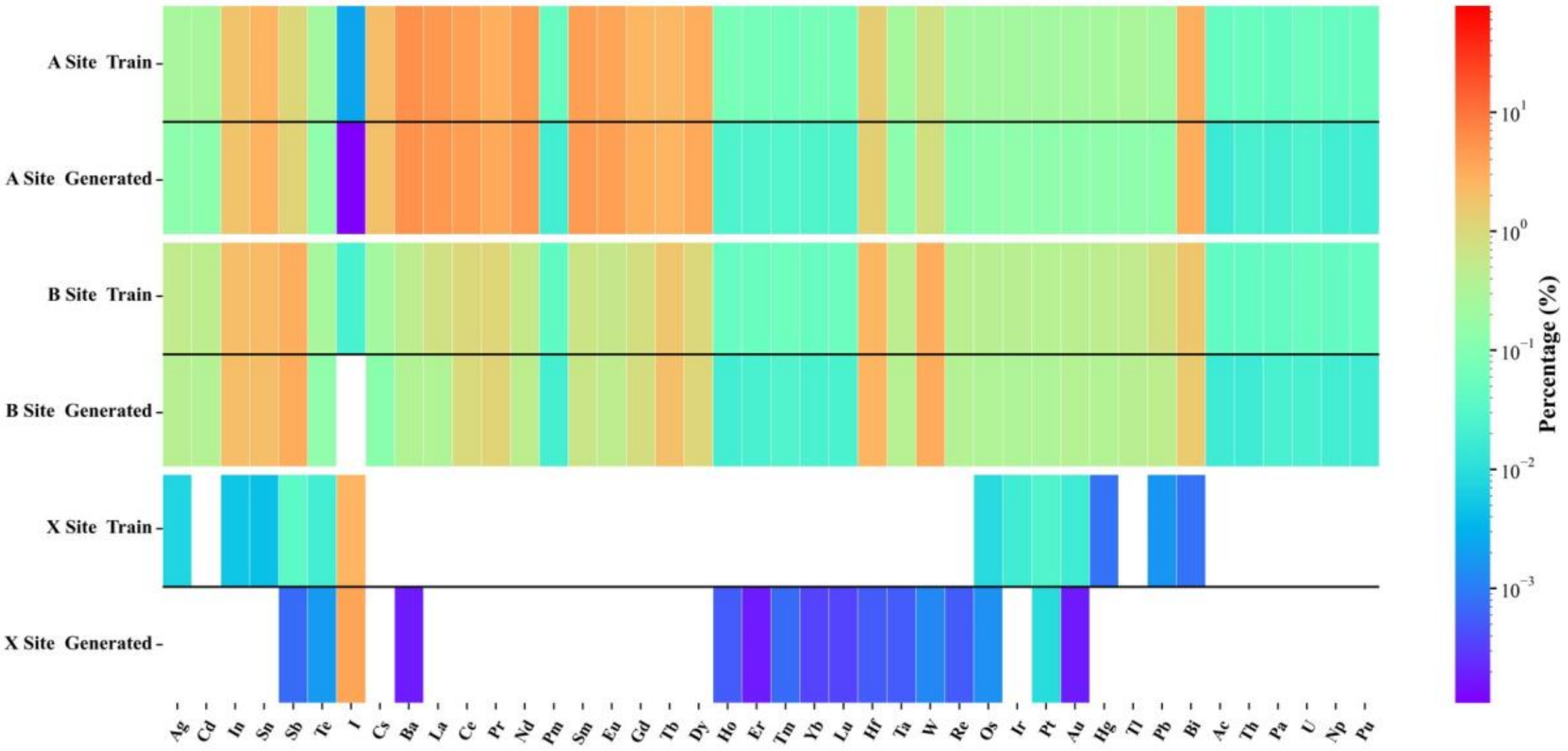

(b) (list continued)

**Figure 4:** Comparison of elemental distributions in training and generated perovskites.

Finally, SHAP (SHapley Additive exPlanations) analysis was performed on the 20 most important features to enhance model interpretability.

We benchmarked three gradient-boosting regression models for predicting the formation energy, $E_{form}$(eV/atom) [69]. The corresponding test-set performance metrics are summarized in Table 1. All three models achieved high predictive accuracy $R^2_{\text{test}} > 0.93$, demonstrating that gradient-boosted decision trees effectively capture the composition–property relationships of perovskite materials. Among the evaluated models, LightGBM exhibited the best generalization performance, achieving the lowest test error. XGBoost yielded slightly lower predictive accuracy but demonstrated the smallest cross-validation variance, indicating greater robustness across different data partitions. CatBoost achieved performance comparable to that of XGBoost, with only marginal differences in the evaluation metrics.

Compared with previously reported machine-learning models for predicting the formation energies of perovskites, our approach achieves higher predictive accuracy [70, 71, 72]. These results highlight the effectiveness of the optimized descriptor set and Bayesian hyperparameter optimization strategy, indicating that gradient-boosting frameworks can achieve highly competitive predictive performance for this task. Owing to its superior generalization performance and relatively high interpretability, LightGBM was selected as the final predictive model for the subsequent SHAP analysis.

SHAP analysis was performed to quantify the contributions of the input descriptors to the predicted formation energy of the perovskites. As shown in Figure 5(a), the mean absolute SHAP values identify average number of d electrons $\overline{N}_d$, average electronegativity $\overline{\chi}$, and average number of unpaired electrons (or valence electrons) $\overline{N}_u$ as the most influential descriptors governing the prediction of formation energy. Their consistently large SHAP values indicate that these features make the strongest contributions to the model output and therefore play a dominant role in determining the predicted thermodynamic stability of the perovskite compositions.

Conversely, descriptors such as $R_{\text{ion}}^{\min}$ and $\overline{C}_p$ exhibit smaller SHAP contributions but still play a measurable role in determining the predicted formation energy by influencing ionic packing efficiency and lattice vibrational properties. Figure 5(b) further presents the SHAP value distributions for the individual descriptors, illustrating both the magnitude and direction of their contributions to the model predictions. The observed trends indicate that increasing $\overline{N}_d$ and $\overline{\chi}$ is generally associated with higher predicted formation energies, whereas larger values of $R_{\text{ion}}^{\min}$ and $\overline{C}_p$) are associated with lower formation energies, suggesting enhanced thermodynamic stability and stronger bonding interactions [73, 74]. Overall, the SHAP analysis is fully consistent with established thermodynamic principles: the most influential descriptors characterize the global chemical environment of the perovskite composition rather than site-specific features, indicating that the model primarily relies on composition-wide chemical trends to predict formation energy.

We further benchmarked the same set of gradient-boosting regression models for predicting the Goldschmidt tolerance factor, $(t_G)$[75], a classical geometric descriptor of perovskite formability. Although the Goldschmidt tolerance factor is formally defined only for idealized $ABX_3$ perovskites, many experimentally realized perovskite families including double, mixed-cation, and mixed-anion compositions fall outside the assumptions underlying the analytical expression. Consequently, the conventional ionic-radius-based formulation has limited applicability to chemically complex perovskite systems. To address these limitations, we employed machine-learning models that learn the relationship between composition and the Goldschmidt tolerance factor directly from the data. Unlike the analytical expression, these models can capture complex, nonlinear compositional dependencies that extend beyond the simple ionic-radius approximation, thereby providing more accurate and broadly applicable predictions of perovskite formability.

The three models also delivered strong performance on the Goldschmidt tolerance factor, with all achieving $R_{\text{test}}^2 > 0.93$ (Table 2). The low prediction errors confirm that the descriptor set adequately resolves the geometric constraints encoded in $t_G$, even for compositions that deviate from the ideal $ABX_3$ formula.

CatBoost yielded the highest point estimate of $R_{\text{test}}^2$, whereas LightGBM exhibited smaller variance across the cross-validation splits, indicating greater robustness in terms of generalization. Based on its favorable balance between predictive accuracy and robustness, LightGBM was selected as the final model for the subsequent interpretability analysis. Feature attribution for the tolerance factor model, in figure 6, highlights the dominant role of A-site ionic radii ($R_{\text{ion,A}}^{\max}$,$R_{\text{ion,A}}^{\min}$), with secondary contributions from the B-site dipole polarizability and the spread of ionic radii ($\sigma_{R_{\text{ion}}}$). This feature hierarchy is consistent with the geometric basis of $t_G$, in which the relative size compatibility of the A- and B-site cations plays a central role [76, 77]. Compared with previously reported machine-learning approaches for predicting the Goldschmidt tolerance factor, our framework achieves improved predictive consistency and shows strong agreement with the underlying geometric and chemical trends, indicating competitive predictive performance [71, 78].

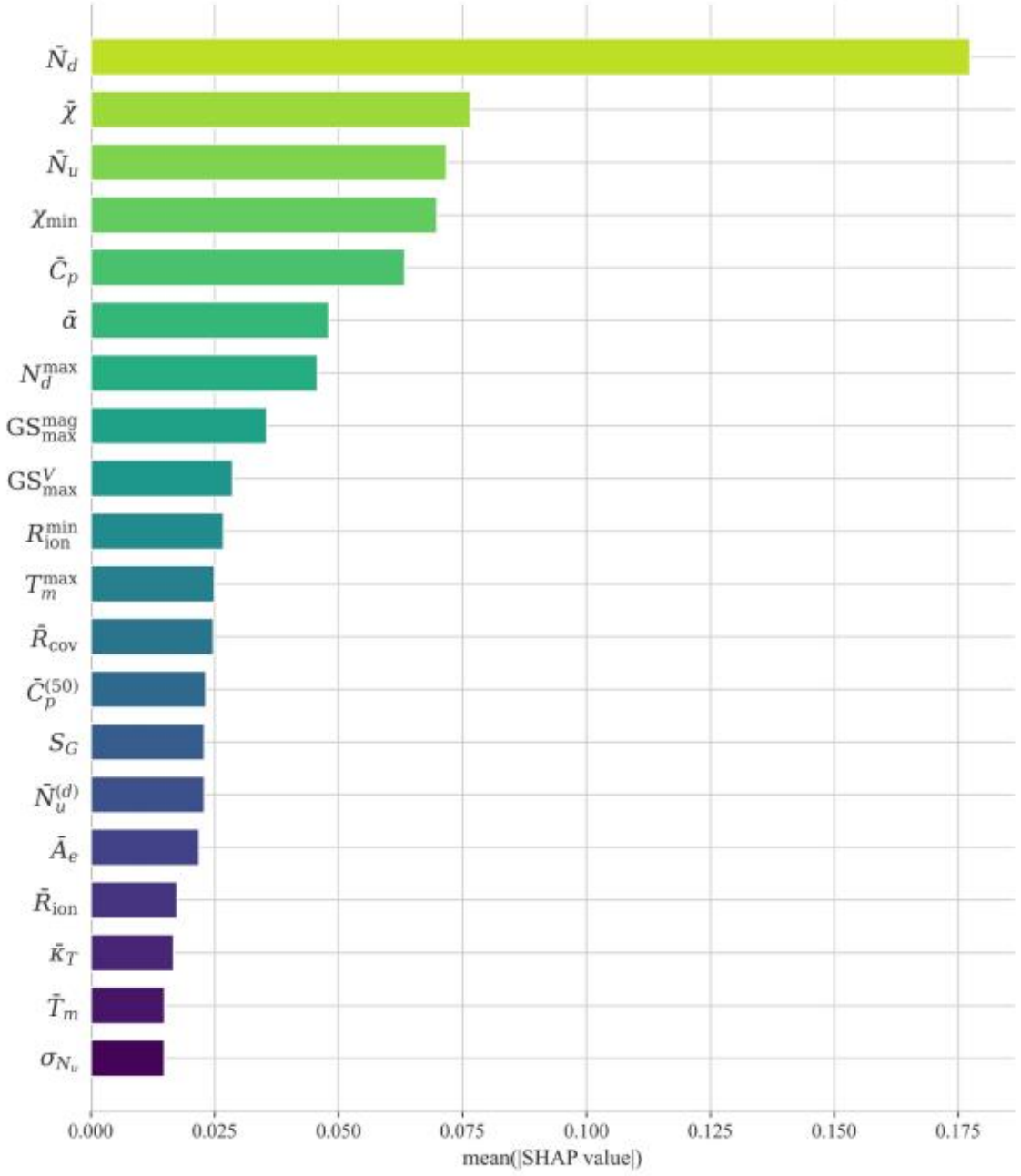

(a)

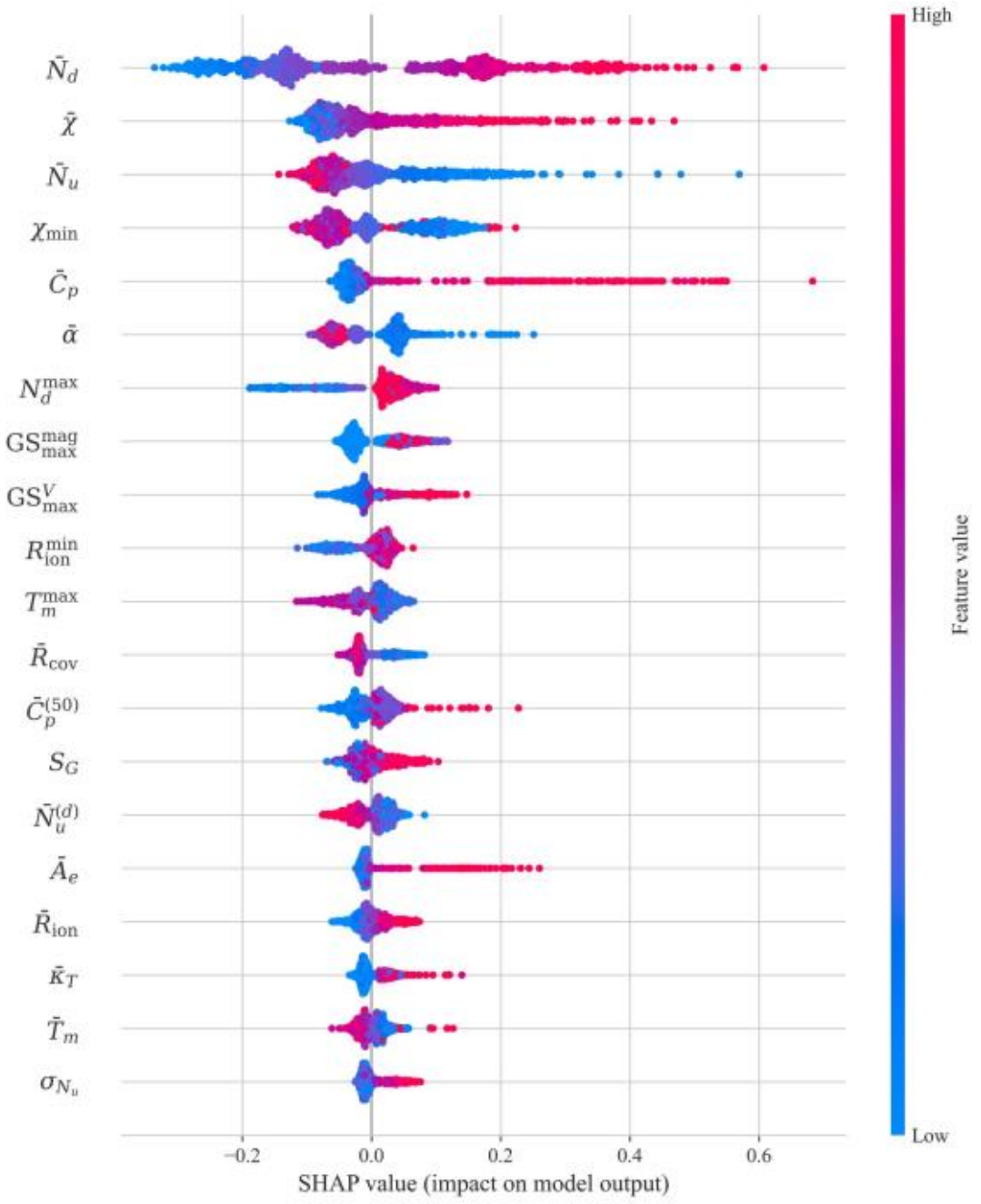

(b)

**Figure 5:** (a) SHAP summary plot for formation energy prediction. (b) Mean absolute SHAP values indicating feature importance.

To reliably screen the generated perovskite compositions prior to band-gap prediction, a binary classification model was developed to distinguish semiconducting (gapped) from metallic (gapless) perovskites. On the unseen test set, the classifier achieved an accuracy of 0.9532, a precision of 0.9423, a recall of 0.9654, and an F1-score of 0.9537 for the semiconducting class, with a specificity of 0.9409 and a mean absolute error (MAE) of 0.0468. The classifier also demonstrated strong discriminative performance, with ROC-AUC and PR-AUC values of 0.9895 and 0.9885, respectively. Consistent performance was observed in 10-fold cross-validation, yielding an accuracy of 0.9583, precision of 0.9517, recall of 0.9657, F1-score of 0.9586, specificity of 0.9510, ROC-AUC of 0.9929, and PR-AUC of 0.9926. The consistently high recall is particularly important because it minimizes false negatives, thereby reducing the likelihood that promising semiconducting candidates will be excluded during the screening process. Overall, these results indicate strong predictive and generalization performance of the classifier and are broadly consistent with previously reported machine-learning approaches for band-gap classification of perovskites [79].

To evaluate the predictive performance of machine-learning models for band-gap estimation, we employed a curated dataset comprising 3,469 perovskite compositions with band-gap values calculated using two exchange-correlation functionals within density functional theory (DFT). The dataset includes 2,375 band gaps calculated using the Perdew–Burke–Ernzerhof (PBE) functional and 1,094 obtained using the Heyd–Scuseria–Ernzerhof (HSE06) hybrid functional, covering a broad range of band-gap energies. Importantly, the PBE and HSE06 subsets contain no overlapping chemical compositions, ensuring that the binary fidelity descriptor does not provide cross-fidelity information for the same composition. Owing to the intrinsic complexity of the electronic structures of perovskites and the wide range of their band gaps, accurately predicting this property is challenging and requires robust, well-generalized machine-learning models [80].

Among the evaluated predictors, LightGBM achieved the highest predictive accuracy on the held-out test set, with $R^2 = 0.86 \pm 0.014$ and RMSE = 0.45 eV. CatBoost exhibited comparable predictive accuracy while demonstrating the highest cross-validation stability, with $R^2 = 0.87 \pm 0.016$ and RMSE = 0.48 eV. Although XGBoost showed a relatively small train–test performance gap, this behavior is primarily attributed to its tendency toward underfitting. Therefore, XGBoost was excluded from the final ensemble model. To improve prediction reliability, band-gap predictions were retained only when the predictions from the two selected models showed sufficient agreement. Specifically, predictions were accepted when the absolute difference between the LightGBM and CatBoost outputs was below a predefined threshold of 0.30 eV, and the final band-gap value was calculated as the ensemble average of the two predictions [81, 82]. This consistency criterion reduces the influence of model-specific deviations and provides more robust band-gap estimates [83]. An important outcome of the SHAP analysis is the dominant contribution of the meta-descriptor DFT [84], which encodes whether the target band gap was calculated using the PBE or HSE06 functional. Beyond the meta-descriptor, the features describing the electronic structure of the $B$-site and the compositional heterogeneity, namely $N_{v,B}^{\mathrm{max}}$, $\alpha_{B}^{\mathrm{max}}$, $\sigma_{R_{\mathrm{ion}}}$, and $A_{e}^{\mathrm{max}}$, make the largest contributions to band gap prediction (Figure 7(a)). The scatter pattern in Figure 7(b) shows that the influence of these features is nonlinear and depends on their magnitude: high and low values of a given feature fall on opposite sides of zero SHAP value, and for some features, such as $N_{v,B}^{\mathrm{max}}$, the overlap between high- and low-valued points suggests interactions with other features. In contrast, the features at the bottom of the ranking (e.g., $N_{v}^{\mathrm{sub}}$ and $I_{1,B}^{\mathrm{max}}$) contribute negligibly, indicating that the model relies mainly on a limited set of physico-chemical descriptors, which is consistent with the physics governing the band structure of perovskites [85]. To ensure that this functional-dependent information was properly captured, the relative weight of DFT was explicitly optimized during model training. The optimal weighting factor, identified through the Optuna framework, was essential for enabling the models to learn the systematic trends associated with different exchange-correlation functionals. This strategy is consistent with established practices in machine-learning-based materials modeling [86]

Although conventional statistical metrics provide an overall assessment of model performance, validation against representative compounds with independently available DFT reference data provides an additional evaluation of the predictive models on compositions outside the training datasets. To this end, ten representative perovskite compounds were selected from the Materials Project database, covering oxide, double, halide, and hybrid perovskite families. These compounds were not included in the training datasets and were intentionally selected to span a chemically diverse range of compositions. The corresponding Materials Project identifiers are provided to ensure full traceability of the reference structures and DFT data used for external validation.

As summarized in Table 3, the predicted band gaps and formation energies show good agreement with the corresponding DFT reference values across the selected chemically diverse compositions. For the ten validation compounds, the mean absolute error (MAE) was 0.162 eV for the band gap and 0.099 eV/atom for the formation energy. The reference band-gap values correspond to HSE06 calculations reported in the Materials Project database, providing a higher-level DFT reference for evaluating the band-gap predictions. This external validation provides an additional assessment of the predictive models on previously unseen, experimentally reported perovskite compositions and complements the conventional cross-validation metrics.

It is important to note, however, that this validation does not constitute direct higher-fidelity DFT validation of the newly generated candidates [87]. In particular, Materials Project reference data are available for previously reported compounds and therefore cannot establish the actual thermodynamic stability or electronic properties of the newly generated compositions. Accordingly, the screened candidates presented in the following section should be regarded as computationally predicted materials rather than DFT-validated compounds. Higher-fidelity electronic-structure calculations and, ultimately, experimental investigations would be required to confirm their stability and predicted properties. Nevertheless, the independent validation on chemically diverse, previously unseen compositions provides supporting evidence for the predictive capability of the developed models and supports their application to large-scale screening of the generated candidate space.

### 3.3. Screening of generated perovskites

A multistage screening protocol was applied to the 490,000 compositions generated by the WGAN-GP to progressively narrow the candidate space using complementary thermodynamic, geometric, electronic, and model-consistency criteria. The screening procedure comprised a predicted formation energy threshold of $E_{\text{form}} \leq -0.2 \text{ eV/atom}$, a Goldschmidt tolerance factor range of $0.80 \leq t_G \leq 1.05$, nonmetallic character as predicted by the classification model, and a maximum absolute difference of 0.30 eV between the band gap predictions of the LightGBM and CatBoost models. Multicriteria screening strategies that combine energetic, structural, and electronic descriptors have been widely used in machine-learning-assisted materials discovery [88, 89, 90, 91, 92, 93]. In particular, the adopted formation energy threshold is consistent with previous ML-assisted screening of lead-free hybrid and inorganic perovskites. Cai et al. employed a criterion of $E_{\text{form}} < -0.2\text{eV/atom}$ to screen lead-free hybrid organic–inorganic double perovskites [94], while more recent screening of all-inorganic perovskites adopted less restrictive thresholds of −0.08 and −0.15 eV/atom as practical and ideal energetic criteria, respectively [88]. Thus, the value of −0.2 eV/atom adopted in this study represents a comparatively restrictive energetic filter intended to retain candidates with sufficiently negative predicted formation energies.

Because the band gap targets in the present study correspond to HSE06 calculations, the associated machine-learning uncertainty is nonnegligible. Previous ML studies have reported HSE-level band gap prediction errors ranging from approximately 0.12 eV for halide perovskites to 0.24 eV for mixed-cation halide perovskites, while an HSE06-band gap prediction study for two-dimensional semiconductors reported an RMSE of 0.372 eV [95, 96, 97]. These results illustrate that the achievable accuracy of HSE-level band gap prediction depends on the material class, dataset, descriptors, and learning model. Accordingly, the 0.30 eV criterion adopted here is not interpreted as the absolute prediction error, an upper bound on the prediction uncertainty, or a confidence interval for either regression model. Rather, it is used specifically as an inter-model consistency criterion: a generated composition is retained only when $\left| E_g^{\text{LightGBM}} - E_g^{\text{CatBoost}} \right| < 0.30 \text{ eV}$. The adopted threshold corresponds to approximately 66.7% of the LightGBM test RMSE and 62.5% of the CatBoost test RMSE, thereby requiring the two independently trained regression models to agree more closely than the overall test error scale of either model. This condition does not imply that the absolute prediction error of the retained candidates is smaller than 0.30 eV; instead, it preferentially retains compositions for which the predicted HSE06 band gap is relatively insensitive to the choice of regression algorithm. Such model disagreement can provide a useful indication of potentially limited predictive reliability, particularly in regions of chemical space where model knowledge is less certain. The sequential application of all screening criteria reduced the initial generated space from 490,000 compositions to 96,684 screened perovskite candidates, yielding a substantially more constrained and internally consistent candidate space.

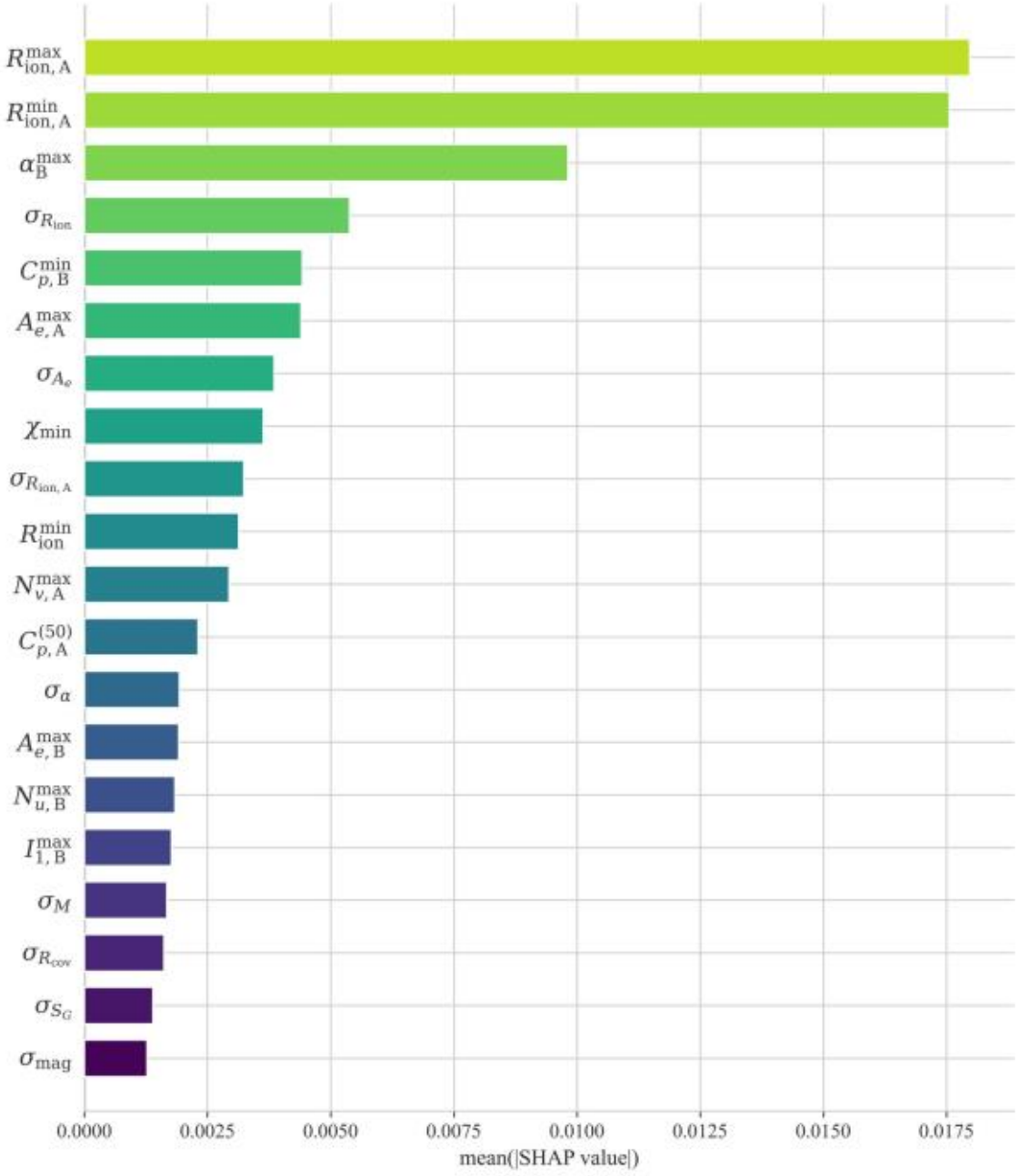

(a)

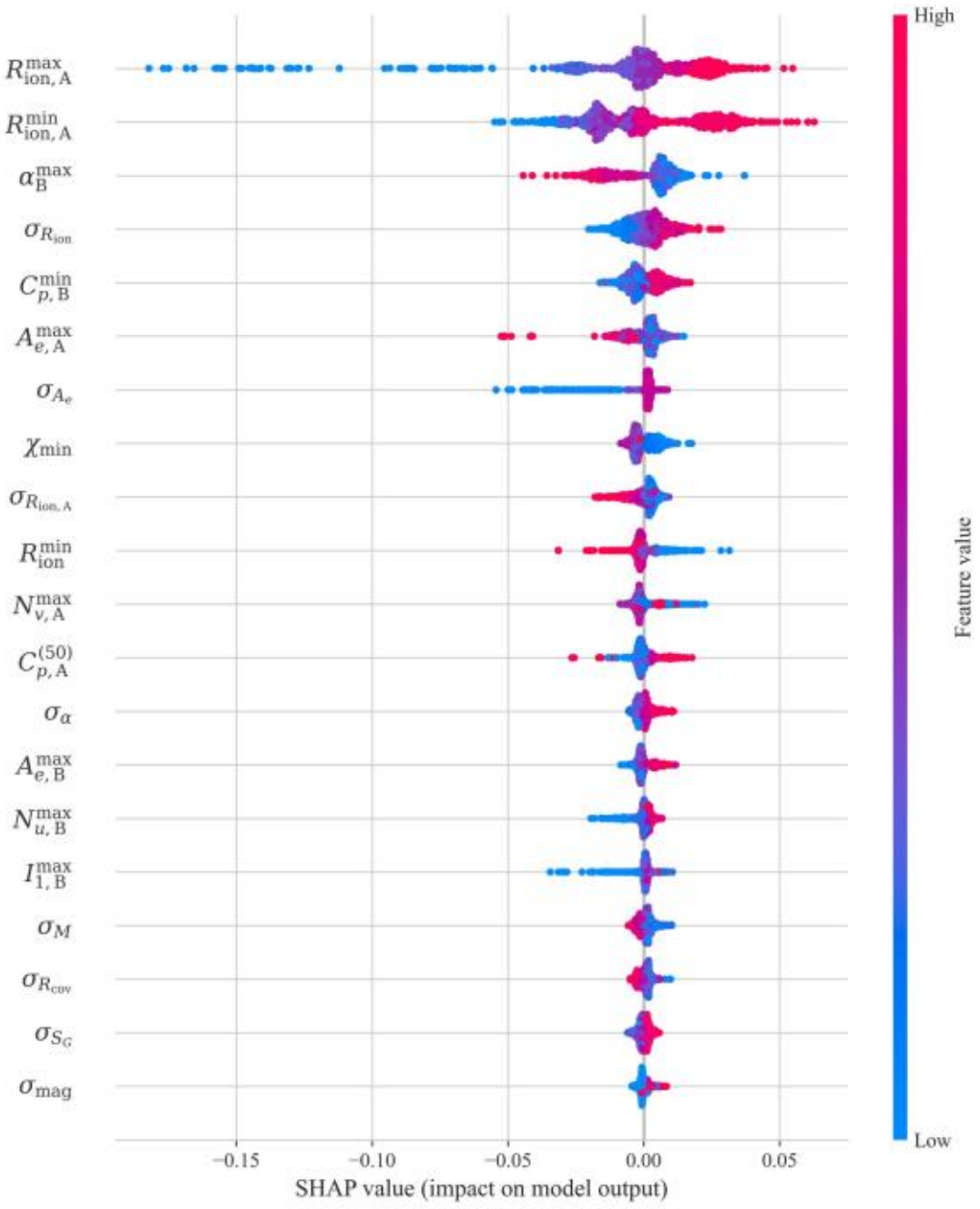

(b)

**Figure 6:** (a) SHAP summary plot for tolerance factor prediction. (b) Mean absolute SHAP values indicating feature importance.

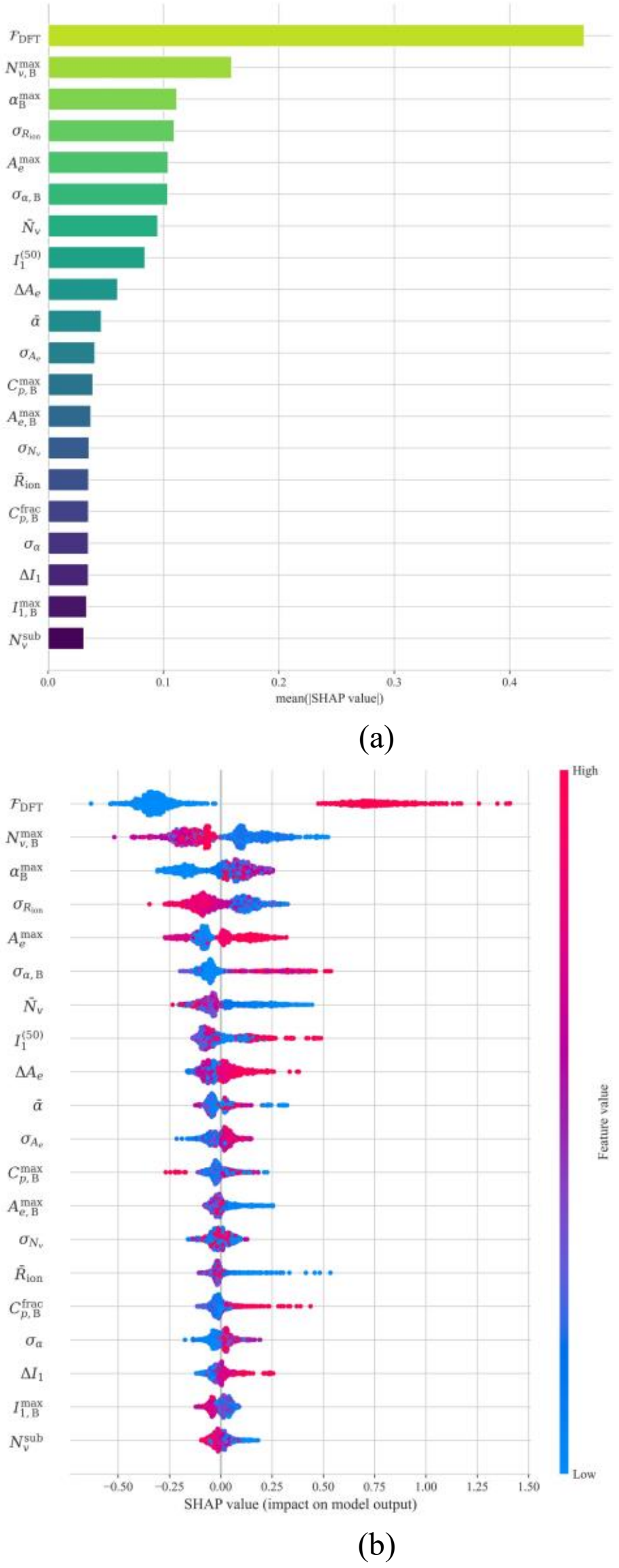

**Figure 7:** (a) SHAP summary plot for band gap prediction. (b) Mean absolute SHAP values indicating feature importance.

The resulting chemical space was further examined using the hexbin distributions shown in Figures 8. The $E_{\mathrm{form}}$–$E_g$ distribution reveals a dense region of candidates characterized by negative formation energies and moderate band gap values, indicating that the screening procedure retained a broad range of thermodynamically favorable compositions while simultaneously constraining their predicted electronic properties. The corresponding $t_G - E_{\mathrm{form}}$ distribution shows that the retained candidates are concentrated predominantly within the central portion of the allowed tolerance factor interval, with a pronounced population around $t_G \approx 0.85$–$0.95$. This concentration is consistent with a geometrically favorable range for perovskite structures and suggests that the generated compositions do not merely satisfy the imposed boundaries but are preferentially distributed within a narrower region of the screened chemical space.

**Table 3**
Validation of the proposed machine-learning models using representative perovskite compounds selected from the Materials Project database.

| Compound | $E_g^{\mathrm{DFT}}$ (eV) | $E_g^{\mathrm{Pred.}}$ (eV) | $E_{\mathrm{form}}^{\mathrm{DFT}}$ (eV/atom) | $E_{\mathrm{form}}^{\mathrm{Pred.}}$ (eV/atom) |
| --- | --- | --- | --- | --- |
| $LaAlO_3$ (mp-696871) | 3.579 | 3.445 | -3.494 | -3.504 |
| $NaNbO_3$ (mp-1188528) | 2.853 | 2.802 | -2.842 | -2.656 |
| $NaTaO_3$ (mp-676280) | 3.407 | 3.065 | -2.967 | -2.801 |
| $Ba_2PrNbO_6$ (mp-552176) | 3.050 | 3.095 | -3.354 | -3.307 |
| $Sr_2NiWO_6$ (mp-20794) | 2.941 | 2.833 | -2.598 | -2.512 |
| $KBaGdWO_6$ (mp-1523221) | 2.776 | 2.646 | -2.937 | -2.998 |
| $BaCaSmNbO_6$ (mp-1522546) | 3.069 | 3.130 | -3.379 | -3.432 |
| $Sr_2ZnWO_6$ (mp-19282) | 3.410 | 2.943 | -2.664 | -2.728 |
| $TlHgCl_3$ (mp-1105094) | 2.671 | 2.677 | -1.142 | -1.289 |
| $NH_4PbI_3$ (mp-1040455) | 2.754 | 3.026 | -0.507 | -0.674 |

To further illustrate the characteristics of the screened chemical space, twelve representative candidates were selected from the 96,684 retained compositions and are summarized in Table 4. The predicted band gaps of these representative candidates span a relatively broad range, illustrating the diversity of predicted electronic properties retained after the generative and screening procedures. Similarly, the formation energies vary considerably among the selected compositions, despite all candidates satisfying the prescribed stability threshold. This variation suggests that the screening procedure does not reduce the generated chemical space to a narrow subset of chemically similar compositions. Instead, the selected candidates illustrate a diverse range of materials with distinct thermodynamic and electronic characteristics.

**Table 4**
Representative perovskite candidates selected from the generated composition space after applying the screening criteria.

| Chemical Formula | $t_G$ | $E_{\mathrm{form}}$ (eV/atom) | $E_g$ (eV) |
| --- | --- | --- | --- |
| $MA_2GeSnI_6$ | 0.934 | -1.017 | 1.563 |
| $MA_2AgInI_6$ | 0.892 | -0.982 | 1.488 |
| $AzSnI_3$ | 0.952 | -0.741 | 2.574 |
| $Rb_2ScBr_6$ | 1.044 | -1.151 | 3.534 |
| $Pr_2MgSnO_6$ | 0.848 | -3.098 | 3.257 |
| $Gd_2BiFeO_6$ | 0.858 | -2.621 | 2.471 |
| $K_2GaTiO_6$ | 0.912 | -2.285 | 3.361 |
| $Cs_2SnBaI_6$ | 0.990 | -1.291 | 3.461 |
| $Cs_2SrSnI_6$ | 1.029 | -1.144 | 3.476 |
| $RbSrNOF_2$ | 0.850 | -1.677 | 4.693 |
| $TlCdF_4$ | 0.917 | -0.568 | 4.080 |
| $TlMnOF_2$ | 0.902 | -1.439 | 3.371 |

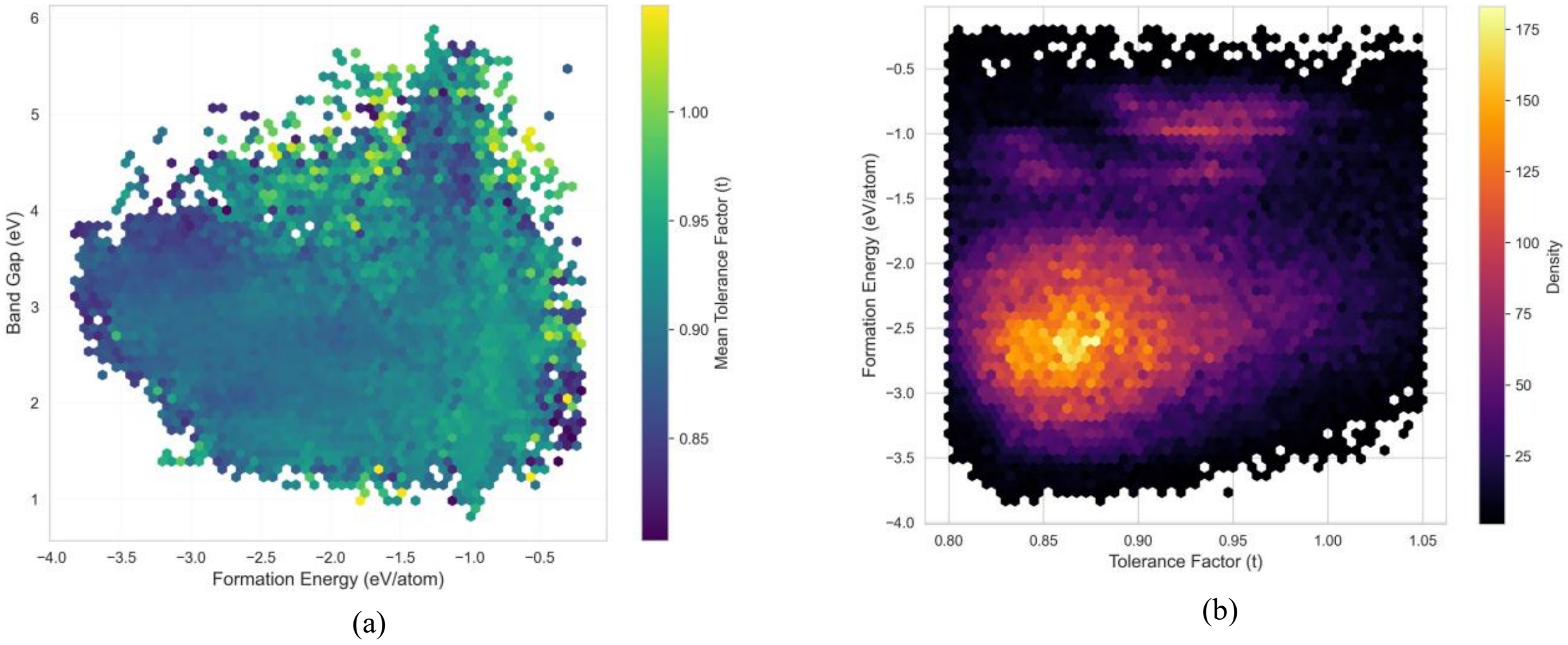

**Figure 8:** (a) Band gap versus formation energy, colored by mean tolerance factor. (b) Density distribution of formation energy as a function of tolerance factor.

Overall, the combination of generative modeling, thermodynamic and geometric screening, electronic-property classification, and inter-model consistency provides an effective strategy for reducing a large, unconstrained composition space to a substantially smaller set of screened perovskite candidates with favorable predicted properties. The 96,684 retained compositions therefore constitute a chemically and structurally constrained candidate space from which representative compounds can be selected for subsequent analysis. The examples presented in Table 4 illustrate the diversity of the screened space and show that the proposed workflow retains chemically distinct perovskite compositions while simultaneously enforcing consistent thermodynamic, structural, and electronic-property constraints.

## 4. Conclusion

In this study, we developed an integrated machine-learning framework for exploring the compositional space of perovskite materials by combining generative modeling, multiproperty prediction, and systematic screening. The WGAN-GP generated 490,000 candidate compositions, substantially expanding the accessible chemical space and enabling the exploration of chemically diverse perovskite configurations beyond those represented in the original dataset. The generated compositions were subsequently evaluated using machine-learning models to predict key descriptors of thermodynamic stability and structural feasibility, including formation energy and the Goldschmidt tolerance factor. The gradient-boosting models exhibited strong predictive performance, with all evaluated models achieving ($R^2_{\text{test}} > 0.93$) for both formation energy and the tolerance factor. Among these models, LightGBM provided the most favorable balance between predictive accuracy and generalization and was therefore selected as the final model for interpretation and screening.

The interpretability analysis further indicated that the model predictions were predominantly governed by chemically meaningful descriptors rather than apparent spurious correlations. In particular, the dominant descriptors identified for formation energy prediction were associated with the electronic and chemical characteristics of the constituent elements. In contrast, the tolerance factor model was primarily influenced by A-site ionic radii and related geometric descriptors. These trends are consistent with established chemical and structural principles reported in the literature, supporting the physical plausibility of the learned composition–property relationships. The combination of predictive modeling and feature attribution therefore provides not only accurate property estimates but also an interpretable representation of the chemical factors underlying the predicted behavior of the generated compositions.

Overall, the results demonstrate that integrating WGAN-GP with machine-learning-based property prediction and systematic screening provides an effective and scalable strategy for computational perovskite discovery. Rather than relying solely on the enumeration of known compositions, the proposed framework enables the generation of chemically diverse hypothetical candidate compositions, quantitative prediction of their properties, and prioritization of compositions that satisfy multiple thermodynamic, structural, and electronic criteria. The resulting workflow provides a practical route for navigating the high-dimensional compositional space of perovskites and identifying candidates with favorable predicted properties for further investigation. Nevertheless, the screened candidates remain computational predictions and require subsequent validation using higher-fidelity electronic-structure calculations and, ultimately, experimental studies before their stability and properties can be established conclusively.

# A. Appendix A

Tables 5 and 6 summarize the final architecture and training configuration of the WGAN-GP framework used throughout this study. The reported generator and discriminator structures, together with the associated optimization settings, correspond to the exact configuration employed in all experiments. The combination of fully connected layers, transposed convolutions, batch normalization, LeakyReLU activations, and Wasserstein training with gradient penalty was selected to promote stable adversarial optimization.

Tables 7, 8, 9, 10, and 11 report the optimized hyperparameters of the machine learning models used for the formation energy, Goldschmidt tolerance factor, metal/nonmetal classification, and band gap prediction tasks. All parameter sets were obtained through Optuna-based hyperparameter optimization using 10-fold cross-validation and were subsequently used in the final reported experiments. The selected configurations reflect a balance between predictive accuracy, model complexity, and regularization, thereby improving generalization performance while reducing the risk of overfitting across the different learning tasks. Table 12 provides a description of the most important descriptors used in the machine learning models. These features were generated primarily using the descriptor libraries available in Matminer, Magpie, Mendeleev, and Pymatgen, together with statistical aggregation functions calculated from the elemental properties. In addition to composition-based descriptors, site-specific features associated with the A-, B-, and X-site atoms were incorporated to capture the distinct chemical roles of different lattice positions and improve the representational power of the feature set.

**Table 5**
Detailed architecture of the WGAN-GP generator and discriminator networks.

| Network | Layer | Output shape | Details |
| --- | --- | --- | --- |
| Generator | Noise input | (100) | Gaussian noise |
| | Dense | (512) | LeakyReLU ($\alpha = 0.2$) |
| | Batch Normalization | (512) | – |
| | Dense | (84 × 128) | LeakyReLU ($\alpha = 0.2$) |
| | Batch Normalization | (84 × 128) | – |
| | Reshape | (84, 128) | – |
| | Conv1DTranspose | (84, 512) | Kernel=5, LeakyReLU |
| | Batch Normalization | (84, 512) | – |
| | Conv1DTranspose | (84, 128) | Kernel=5, LeakyReLU |
| | Conv1DTranspose | (84, 4) | Kernel=5, Tanh |
| Discriminator | Target input | (84, 4) | Generated/real targets |
| | Dense | (512) | LeakyReLU ($\alpha = 0.2$) |
| | Dropout | (512) | Rate = 0.2 |
| | Dense | (1024) | LeakyReLU ($\alpha = 0.2$) |
| | Dropout | (1024) | Rate = 0.2 |
| | Dense | (256) | LeakyReLU ($\alpha = 0.2$) |
| | Dropout | (256) | Rate = 0.2 |
| | Dense | (1) | Linear output |

**Table 6**
Training configuration and hyperparameters of the WGAN-GP model.

| Parameter | Value |
| --- | --- |
| GAN framework | WGAN with Gradient Penalty (WGAN-GP) |
| Latent dimension | 100 |
| Critic steps | 5 |
| Batch size | 128 |
| Random seed | 42 |
| Input scaling | MinMaxScaler |
| Generator optimizer | Adam |
| Discriminator optimizer | Adam |
| Learning rate | $1 \times 10^{-4}$ |
| Adam $\beta_1$ | 0.0 |
| Adam $\beta_2$ | 0.9 |
| Gradient penalty weight ($\lambda$) | 10.0 |
| Generator output activation | Tanh |
| Discriminator output activation | Linear |
| Loss functions | Wasserstein loss |

**Table 7**
Optimized hyperparameters of the LightGBM model used for formation energy prediction.

| Hyperparameter | Value |
| --- | --- |
| Number of estimators ($n_{\text{estimators}}$) | 939 |
| Learning rate | 0.0381 |
| Number of leaves | 173 |
| Maximum tree depth | 8 |
| Minimum child samples | 80 |
| Subsample ratio | 0.893 |
| Feature subsample ratio | 0.638 |
| L1 regularization ($\alpha$) | 9.55 |
| L2 regularization ($\lambda$) | 9.41 |

**Table 8**
Optimized hyperparameters of the LightGBM model used for Goldschmidt tolerance factor prediction.

| Hyperparameter | Value |
| --- | --- |
| Number of estimators ($n_{\text{estimators}}$) | 719 |
| Learning rate | 0.0667 |
| Number of leaves | 172 |
| Maximum tree depth | 14 |
| Minimum child samples | 14 |
| Subsample ratio | 0.554 |
| Feature subsample ratio | 0.691 |
| L1 regularization ($\alpha$) | $6.20 \times 10^{-4}$ |
| L2 regularization ($\lambda$) | $1.81 \times 10^{-5}$ |

**Table 9**
Optimized hyperparameters of the XGBoost classifier used for metal/nonmetal classification.

| Hyperparameter | Value |
| --- | --- |
| Number of estimators ($n_{\text{estimators}}$) | 243 |
| Maximum tree depth | 8 |
| Learning rate | 0.0516 |
| Subsample ratio | 0.885 |
| Feature subsample ratio | 0.647 |
| Minimum child weight | 0.206 |
| Gamma | 0.459 |
| L1 regularization ($\alpha$) | $1.76 \times 10^{-7}$ |
| L2 regularization ($\lambda$) | 0.407 |
| Evaluation metric | Logarithmic loss |

**Table 10**
Optimized hyperparameters of the LightGBM model used for band gap prediction.

| Hyperparameter | Value |
| --- | --- |
| Number of estimators ($n_{\text{estimators}}$) | 793 |
| Learning rate | 0.0871 |
| Number of leaves | 30 |
| Maximum tree depth | 8 |
| Minimum child samples | 28 |
| Minimum child weight | 0.0429 |
| Subsample ratio | 0.890 |
| Feature subsample ratio | 0.554 |
| L1 regularization ($\alpha$) | 0.112 |
| L2 regularization ($\lambda$) | 0.0070 |

**Table 11**
Optimized hyperparameters of the CatBoost model used for band gap prediction.

| Hyperparameter | Value |
| --- | --- |
| Number of boosting iterations | 724 |
| Learning rate | 0.0671 |
| Tree depth | 7 |
| L2 leaf regularization | 1.59 |
| Random strength | 0.704 |
| Subsample ratio | 0.700 |
| Feature subsample per level | 0.866 |
| Minimum data in leaf | 12 |
| Grow policy | Depthwise |
| Number of borders | 58 |

**Table 12**
Descriptions of the Features.

| Symbol | Physical meaning | Symbol | Physical meaning |
| --- | --- | --- | --- |
| $\overline{N}_d$ | Mean number of d-valence electrons | $\overline{\chi}$ | Mean electronegativity |
| $\overline{N}_u$ | Mean number of unfilled orbitals | $\chi_{\text{min}}$ | Minimum electronegativity |
| $\overline{C}_p$ | Mean specific heat capacity | $\overline{\alpha}$ | Mean dipole polarizability |
| $N_d^{\text{max}}$ | Maximum number of d-valence electrons | $GS_{\text{mag}}^{\text{max}}$ | Maximum ground-state magnetic moment |
| $GS_V^{\text{max}}$ | Maximum ground-state atomic volume | $R_{\text{ion}}^{\text{min}}$ | Minimum ionic radius |
| $T_m^{\text{max}}$ | Maximum melting temperature | $\overline{R}_{\text{cov}}$ | Mean covalent radius |
| $\tilde{C}_p$ | Median specific heat capacity | $S_G$ | Mean space-group number |
| $\overline{N}_u^{(d)}$ | Mean number of unfilled d-orbitals | $\overline{A}_e$ | Mean electron affinity |
| $\overline{R}_{\text{ion}}$ | Mean ionic radius | $\tilde{\kappa}_T$ | Median thermal conductivity |
| $\overline{T}_m$ | Mean melting temperature | $\sigma_{N_u}$ | Variance of unpaired electrons |
| $R_{\text{ion,A}}^{\text{max}}$ | Maximum ionic radius of A-site element | $R_{\text{ion,A}}^{\text{min}}$ | Minimum ionic radius of A-site element |
| $\alpha_B^{\text{max}}$ | Maximum dipole polarizability of B-site element | $\sigma_{R_{\text{ion}}}$ | Deviation of ionic radius |
| $C_{p,B}^{\text{min}}$ | Minimum specific heat of B-site atoms | $A_{e,A}^{\text{max}}$ | Maximum electron affinity of A-site element |
| $\sigma_{A_e}$ | Deviation of electron affinity | $\sigma_{R_{\text{ion,A}}}$ | Deviation of ionic radius for A-site cations |
| $R_{\text{ion}}^{\text{min}}$ | Minimum ionic radius in the compound | $N_{v,A}^{\text{max}}$ | Maximum valence electrons in A-site |
| $\tilde{C}_{p,A}$ | Median specific heat of A-site atoms | $\sigma_\alpha$ | Deviation of dipole polarizability |
| $A_{e,B}^{\text{max}}$ | Maximum electron affinity of B-site element | $N_{u,B}^{\text{max}}$ | Maximum unpaired electrons in B-site element |
| $I_{1,B}^{\text{max}}$ | Maximum first ionization energy of B-site element | $\sigma_M$ | Deviation of atomic weight |
| $\sigma_{R_{\text{cov}}}$ | Deviation of covalent radius | $\sigma_{S_G}$ | Deviation of space-group number |
| $\sigma_{\text{mag}}$ | Deviation of magnetic moment | $\sigma_{R_{\text{ion}}}$ | Deviation of ionic radius across constituent elements |
| $\tilde{\alpha}$ | Median dipole polarizability | $\tilde{R}_{\text{ion}}$ | Median ionic radius |
| $N_{v,B}^{\text{max}}$ | Maximum valence electrons at B-site | $\sigma_{\alpha,B}$ | Deviation of dipole polarizability at B-site |
| $C_{p,B}^{\text{max}}$ | Maximum specific heat capacity of B-site atoms | $C_{p,B}^{\text{frac}}$ | Fractional maximum specific heat at B-site |
| $A_e^{\text{max}}$ | Maximum electron affinity in the compound | $\tilde{I}_1$ | Median first ionization energy |
| $\Delta A_e$ | Range of electron affinity | $\Delta I_1$ | Range of first ionization energy |
| $\overline{N}_v$ | Mean valence electrons | $\sigma_{N_v}$ | Deviation of valence electron count |
| $N_v^{\text{sub}}$ | Subscript-based mean valence electrons | $F_{\text{DFT}}$ | Exchange-correlation functional of DFT (PBE and HSE) |

# B. Appendix B

To quantitatively assess the quality of the compositions generated by the WGAN-GP model, several complementary metrics were employed to characterize formula-based validity, uniqueness, novelty, elemental diversity, compositional-space diversity, and the spatial relationship between the generated and training datasets. The raw generated compositions were first evaluated according to whether their chemical formulas could be assigned to one of the predefined perovskite families represented in the reference databases. This criterion was calculated as

$$V_{\text{formula}} = \frac{N_{\text{assigned}}}{N_{\text{generated}}} \times 100, \tag{2}$$

where $N_{\text{assigned}}$ is the number of generated compositions whose chemical formulas satisfy the compositional rules of a known perovskite family, and $N_{\text{generated}}$ is the total number of raw generated compositions. This metric evaluates consistency with known perovskite compositional formulas.

To evaluate whether the generator produces distinct compositions rather than repeated instances of the same composition, each composition was converted into a canonical representation. The canonical representation combines the elemental identities and their stoichiometric coefficients across the A, B, and X sites, with identical elements merged and the resulting elemental coefficients sorted deterministically. The uniqueness of the generated set was then calculated as

$$U = \frac{N_{\text{unique}}}{N_{\text{valid}}} \times 100, \tag{3}$$

where $N_{\text{unique}}$ is the number of distinct canonical compositions and $N_{\text{valid}}$ is the number of formula-assigned generated compositions. Composition-level novelty was defined by comparing the canonical representations of the generated compositions with those of the training dataset:

$$N_{\text{novel}} = \frac{N_{\text{unique,,gen}\notin\text{train}}}{N_{\text{unique,,gen}}} \times 100, \tag{4}$$

where $N_{\text{unique,,gen}\notin\text{train}}$ denotes the number of unique generated compositions whose canonical representations do not occur in the training dataset. Thus, novelty measures the fraction of distinct generated compositions that are not exact compositional repetitions of the training data.

Elemental diversity at each crystallographic site was quantified using Shannon entropy. Because the generated materials may contain different stoichiometric coefficients, the elemental probabilities were weighted according to their fractional contribution to the corresponding site. For a given site $s$ and element $i$, the coefficient-weighted probability was defined as

$$p_i^{(s)} = \frac{\sum_{j \in s} c_{ij}}{\sum_k \sum_{j \in s} c_{kj}}, \tag{5}$$

where $c_{ij}$ denotes the stoichiometric coefficient of element $i$ in composition $j$ at site $s$. The coefficient-weighted Shannon entropy was subsequently calculated as

$$H_s = -\sum_i p_i^{(s)} \ln p_i^{(s)}, \tag{6}$$

where $s \in A, B, X$. Higher values of $H_s$ correspond to a more distributed elemental occupancy across the corresponding site, whereas lower values indicate a greater concentration of the elemental distribution toward a smaller number of elements. The same procedure was applied independently to the training and generated datasets, allowing their site-specific elemental diversity to be compared directly.

For quantitative comparison of compositions in the high-dimensional compositional space, each composition was represented using normalized elemental fractions separately for the A, B, and X sites. For each site, the elemental fractions were normalized according to

$$x_i^{(s)} = \frac{c_i^{(s)}}{\sum_k c_k^{(s)}}, \tag{7}$$

where $c_i^{(s)}$ is the coefficient of element $i$ at site $s$.

The internal diversity of the training and generated compositional spaces was quantified using pairwise Euclidean distances between site-aware composition vectors. For two compositions represented by $\mathbf{x}_i$ and $\mathbf{x}_j$, the Euclidean distance was calculated as

$$d_{ij} = \left\| \mathbf{x}_i - \mathbf{x}_j \right\|_2 = (\sum_k \left( x_{ik} - x_{jk} \right)^2)^{1/2}. \tag{8}$$

Because calculating all pairwise distances for very large datasets is computationally expensive, equal-sized random subsets of 3000 compositions were selected from the training and generated datasets using a fixed random seed. The mean and median of the resulting pairwise distance distributions were used as measures of the internal spread of each compositional space. A larger distance indicates greater separation between compositions, whereas a smaller value indicates a more compact distribution.

The spatial relationship between the generated and training compositional spaces was further evaluated using nearest-neighbor distances in both directions. For each generated composition $\mathbf{g}_i$, the distance to its closest training composition was defined as

$$d_{G \to T}(i) = \min_{j \in T} \left\| \mathbf{g}_i - \mathbf{t}_j \right\|_2. \tag{9}$$

where $T$ denotes the training set. The mean and median of these distances quantify how closely the generated compositions are located relative to the training compositional space. Conversely, for each training composition $\mathbf{t}_j$, the distance to its closest generated composition was calculated as

$$d_{T \to G}(j) = \min_{i \in G} \left\| \mathbf{t}_j - \mathbf{g}_i \right\|_2. \tag{10}$$

where $G$ denotes the generated set. This reverse direction evaluates how effectively the generated compositions cover the compositional regions represented in the training dataset.

Both directions were considered because proximity of generated compositions to the training data does not necessarily imply that the generated set provides broad coverage of the training compositional space. For computational reproducibility, the nearest-neighbor analysis was performed using a fixed sampling procedure and the same site-aware compositional representation has described. The resulting mean and median distances were reported to characterize both the overall spatial proximity and the distribution of local deviations between the two compositional spaces.